\documentclass{article}
\usepackage[utf8]{inputenc}
\usepackage{amsmath,amssymb,amsthm}
\usepackage{fullpage}
\usepackage{thm-restate,color,xcolor,xspace}
\usepackage[hidelinks,hypertexnames=false]{hyperref}
\usepackage{cleveref}
\usepackage{algorithm}
\PassOptionsToPackage{noend}{algpseudocode}
\usepackage{algpseudocode}
\usepackage[numbers]{natbib}
\usepackage{graphicx}
\usepackage{tikz}
\usepackage{colortbl}
\usepackage{mathtools}
\usepackage{dsfont}
\usepackage{comment}
\usepackage{bbm}
\usepackage{esvect}
\usepackage{float}

\usepackage{pgfplots}
\pgfplotsset{compat=1.17}

\algrenewcommand\algorithmicrequire{\textbf{Input:}}

\usepackage{booktabs}
 \usepackage{multirow} 

 \usepackage{xcolor}

\newtheorem{theorem}{Theorem}[section]
\newtheorem{definition}[theorem]{Definition}
\newtheorem{lemma}[theorem]{Lemma}

\newtheorem*{theorem*}{Theorem}
\newtheorem*{corollary*}{Corollary}
\newtheorem{corollary}[theorem]{Corollary}

\newtheorem{claim}[theorem]{Claim}
\newtheorem*{claim*}{claim}

\newtheorem{conjecture}[theorem]{Conjecture}

\newcommand{\tO}{\tilde O}

\newcommand{\dist}{\operatorname{dist}}

\title{Distance Preservers of Nearly Conjectured Size}
\author{
    Naomi Green-Maimon \thanks{Weizmann Institute, Israel. Email: \texttt{naomi.green@weizmann.ac.il}.}
    \and
    Merav Parter \thanks{Weizmann Institute, Israel. Email: \texttt{merav.parter@weizmann.ac.il}.
    }
    }
\date{}

\begin{document}
\maketitle

\begin{abstract}
A \emph{distance preserver} of an $n$-vertex graph $G=(V,E)$ is a sparse subgraph $H \subseteq G$ that preserves the exact distances for a given set of $p$ demand pairs in $V\times V$. 
In their seminal work, Coppersmith and Elkin (SODA 2005) introduced this notion and showed that $O(n)$ edges suffice for $p=O(\sqrt{n})$, even in weighted undirected graphs.
A decade later, Bodwin and Vassilevska Williams (SODA 2016) conjectured that, for
unweighted undirected graphs, $O(n+(np)^{2/3})$ edges always suffice.
Their result established the conjecture for $p=\Omega(n)$, leaving open the intermediate regime.

In this work, we prove that every inclusion-minimal distance preserver of an unweighted
undirected graph has
\[
    O\bigl(n+(np\log n)^{2/3}\bigr)
\]
edges, establishing the conjecture up to a sublogarithmic factor.
Our bound polynomially improves upon all previous bounds, including the recent result of
Chen, Chen, Tan, and Yang (2026), for every $p=n^\alpha$ with fixed $\alpha\in(1/2,1)$.

Our proof relies on a new counting argument that exploits the interplay between
the local density of logarithmic-diameter clusters and the global structure of shortest paths.
We partition the preserver into such clusters and assign each edge to a demand that requires it.
By examining how distances from the source of one demand evolve along a shortest path of
another, we identify a class of \emph{exceptional edge pairs}.
We show that any two demands account for only $O(\log^2 n)$ exceptional pairs across all
clusters. Conversely, using a cut-based argument, we show that every sufficiently dense
cluster with $N$ vertices and $M$ edges contains $\Omega(M^3/N^2)$ exceptional pairs.
Combining these two bounds yields our result. As an application, we also obtain pairwise additive $+4$ spanners with improved bounds. 
\end{abstract}

\newpage

\section{Introduction}

How many edges suffice to preserve $p$ distances in an $n$-vertex unweighted
undirected graph? For $p\le\sqrt n$, Coppersmith and Elkin~\cite{CE05} showed
that $O(n)$ edges suffice. For $p\ge n$, Bodwin and Vassilevska Williams~\cite{BodwinVassilevska16}
showed that $O((np)^{2/3})$ edges suffice. The two bounds fit together neatly:
substituting $p=\sqrt n$ into the latter gives exactly $n$. Can we extend the
latter bound all the way down to $\sqrt n$ demands?

Bodwin and Vassilevska Williams conjectured that we can. Yet for every fixed
$1/2<\alpha<1$, the best known upper bound for $p=n^\alpha$ remained
polynomially larger than the conjectured bound. In this paper, we close this
gap throughout the entire range, up to a factor of $(\log n)^{2/3}$.

Coppersmith and Elkin~\cite{CE05} introduced the following problem.
Given a graph $G=(V,E)$ on $n$ vertices and a set $P$ of $p$ demand pairs,
find a sparse spanning subgraph $H\subseteq G$ such that
\[
  \operatorname{dist}_H(s,t)=\operatorname{dist}_G(s,t)
  \qquad\text{for all }(s,t)\in P.
\]
We call $H$ a \emph{distance preserver} for $(G,P)$.

Sparse preservers have been studied in a wide range of settings,
including exact distance preservation in weighted and directed
graphs~\cite{CE05,Bodwin21,KP25,HXX25},
reachability preservation~\cite{AB18,BHT23,BodwinLe25},
and $(1+\varepsilon)$-approximate distance
preservation~\cite{KP22,BW23,ES23,HJS26,KP27}. Throughout, we consider
unweighted undirected graphs.

Coppersmith and Elkin showed that $O(n)$ edges suffice for any $\sqrt n$ demands,
even with arbitrary positive edge weights. They choose one shortest path per demand,
breaking ties \emph{consistently}. Whenever two chosen paths meet twice, they agree
between the two meetings. Thus each pair of paths can branch only at the two ends
of their common subpath. Counting these branching events gives an upper bound of
$O(n+\sqrt n\,p)$ edges. For unweighted graphs, Bodwin and Vassilevska Williams~\cite{BodwinVassilevska16} went beyond
consistent tie-breaking and proved an upper bound of
$O((np)^{2/3}+np^{1/3})$ edges. They conjectured the following.

\begin{conjecture}[Bodwin and Vassilevska Williams~{\cite{BodwinVassilevska16}}]
Every unweighted undirected graph on $n$ vertices with $p$ demand pairs admits
a distance preserver with $O(n+(np)^{2/3})$ edges.
\end{conjecture}

Bodwin and Vassilevska Williams~\cite{BodwinW21} remarked that the $np^{1/3}$
term arises \lq\lq for purely technical reasons\rq\rq{} and is \lq\lq unlikely to be really
needed.\rq\rq{} Yet this term appears to be inherent in the way their argument
groups demands. Each group consists of paths meeting the neighborhood of a
single vertex, and the analysis pays an additive $O(n)$ edges per group.
In the intermediate range, these linear costs alone can exceed the
entire conjectured bound.

Chen, Chen, Tan, and Yang~\cite{CCTY26} recently showed how to reduce this
cost. By analyzing the growth of neighborhoods in a dense preserver, they
were able to group more demands together using balls of larger radius.
The catch is that the bound for each group deteriorates with the radius.
Balancing these two costs, they obtained a bound of $O(n^{8/9}p^{4/9})$
edges, a polynomial improvement for $p=n^\alpha$ with $7/10<\alpha<1$.
This raises a natural question: can we exploit the proximity of demand paths
without paying a separate linear cost each time we do so?

\smallskip
\textbf{Our results.}
We answer this question affirmatively. Our bound holds for \emph{every} inclusion-minimal preserver.
A preserver is
\emph{inclusion-minimal} if deleting any one of its edges increases the distance of at least one of the given demands.

\begin{theorem}\label{thm:main}
Every inclusion-minimal distance preserver $H$ for $p$ demand pairs in an
$n$-vertex unweighted undirected graph satisfies
\[
  |E(H)|=O\bigl(n+(np\log n)^{2/3}\bigr).
\]
\end{theorem}

Thus one can simply start with $G$ and delete redundant edges in any order
until none remain. In fact, the worst-case size of an inclusion-minimal preserver
coincides with the worst-case size of a minimum-size preserver. Indeed, if $H$ is an inclusion-minimal distance preserver for $(G,P)$, then $H$ is the unique distance preserver for $(H,P)$.

The improvement is polynomial for every fixed $1/2<\alpha<1$ when $p=n^\alpha$.
For instance, at $p=n^{7/10}$, the bounds of Coppersmith and Elkin and of
Chen et al.\ coincide at $O(n^{6/5})$. Our bound is $\widetilde O(n^{17/15})$. 

\begin{center}
\small
\renewcommand{\arraystretch}{1.23}
\begin{tabular}{@{}lll@{}}
\hline
Reference & Number of edges & Range of $p$\\ \hline
Coppersmith and Elkin~\cite{CE05} & $O(\min\{n+\sqrt n\,p,n\sqrt p\})$ & All $p\ge 1$\\
Bodwin and Vassilevska Williams~\cite{BodwinVassilevska16} & $O((np)^{2/3}+np^{1/3})$ & All $p\ge 1$\\
Bodwin~\cite{Bodwin21} & $O(p)$ & $p=\Omega(n^2/\mathrm{RS}(n))$\footnotemark\\
Chen et al.~\cite{CCTY26} & $O(n^{8/9}p^{4/9})$ & $\sqrt n\le p\le n$\\
\textbf{This work} & $O(n+(np\log n)^{2/3})$ & All $p\ge 1$\\ \hline
\end{tabular}%
\footnotetext{The Ruzsa--Szemer\'edi function $\mathrm{RS}(n)$ is defined so that
$n^2/\mathrm{RS}(n)$ is the maximum number of edges in an $n$-vertex graph
whose edges can be partitioned into at most $n$ induced matchings.}
\end{center}

\paragraph{Application to additive spanners.}
Distance preservers are a key ingredient in the construction of additive
spanners~\cite{BodwinVassilevska16}. Given a set $P$ of $p$ demand pairs,
a \emph{pairwise $+\beta$-additive spanner} for $(G,P)$ is a spanning
subgraph $J\subseteq G$ satisfying
$\dist_J(s,t)\le \dist_G(s,t)+\beta$ for every $(s,t)\in P$.
These structures were introduced by Cygan, Grandoni, and
Kavitha~\cite{CGK13}, who obtained pairwise spanners with additive
stretch $O(\log n)$ and $\widetilde{O}(np^{1/4})$ edges.
Kavitha and Varma~\cite{KV15} subsequently obtained pairwise $+2$ spanners
with $\widetilde{O}(np^{1/3})$ edges, and Kavitha~\cite{Kav15} obtained
pairwise $+4$ spanners with $\widetilde{O}(np^{2/7})$ edges.
The logarithmic factors in these two bounds were later removed by
Abboud and Bodwin~\cite{AB16} and Bodwin~\cite{Bod22}, respectively.
Most recently, Chen, Chen, Tan, and Yang~\cite[Theorems~27 and~36]{CCTY26}
obtained pairwise $+2$ spanners with $O(n+n^{9/10}p^{2/5})$ edges and,
for $p\le n^{7/6}$, pairwise $+4$ spanners with
$O(n+n^{24/25}p^{8/25})$ edges.
Combining Theorem~\ref{thm:main} with the sampling reduction of
Chen et al.~\cite{CCTY26}, we obtain the following improvement.

\begin{theorem}\label{thm:pairwise-additive}
Every $n$-vertex unweighted undirected graph with $p$ demand pairs admits a pairwise additive $+4$ spanner with $\tO(n+n^{10/11}p^{4/11})$
edges.
\end{theorem}

For $p=n$, this improves the previous bound from $O(n^{32/25})$ to $\tO(n^{14/11})$.

\paragraph{Our approach.} The proof starts with a consequence of minimality. Assign each edge $e$ of $H$ to a
demand $(s,t)$ whose distance increases upon deleting $e$. Then \emph{every} shortest
$s$--$t$ path in $H$ uses $e$. In particular, we can choose one shortest path per
demand arbitrarily and still cover all the edges of $H$. 
A central ingredient in the argument of Coppersmith and Elkin~\cite{CE05} is the counting of \emph{branching events}, where two paths meet at a vertex and each uses an incident edge that the other does not. Our approach also exploits interactions between paths that come close to one another, even if they never intersect.

A useful observation from~\cite{BodwinVassilevska16,CCTY26} is that if two sources $s,s'$ are at
distance $r$, then along a shortest path starting at $s$, all but at most $2r$ steps
increase the distance from $s'$ by one. Indeed, after $\ell$ steps this distance
must have grown from $r$ to at least $\ell-r$, and each step contributes at most one.
Earlier constructions exploit this observation by finding a small-diameter set
meeting many demand paths and splitting the paths there to obtain nearby sources.
Each such group incurs a separate $O(n)$ cost. Enlarging the set can spread this
cost over more demands, at the expense of a weaker bound on the number of exceptions. 

Our observation is that \emph{two paths need only come close twice}, even if
their sources are far apart. Fix two demands $(s_i,t_i)$ and $(s_j,t_j)$ with
corresponding shortest paths $P_i$ and $P_j$. Let $D$ be a small distance
threshold, with $D=O(\log n)$ in our application. Suppose $x,y$ occur in this
order on $P_i$ and there are vertices $x',y'$ on $P_j$, in either order, with
$\operatorname{dist}(x,x'),\operatorname{dist}(y,y')\le D$.

If $x$ and $y$ are $\ell$ steps apart on $P_i$, then $x'$ and $y'$ are at
least $\ell-2D$ steps apart on $P_j$. Since $P_j$ is a shortest path from
$s_j$, the distances of $x'$ and $y'$ from $s_j$ differ by at least $\ell-2D$.
Thus the distances of $x$ and $y$ from $s_j$ differ by at least $\ell-4D$.
It follows that along $P_i$ from $x$ to $y$, all but at most $4D$ steps
increase the distance from $s_j$ by one if $x'$ precedes $y'$ on $P_j$,
and decrease it by one if the order is reversed.

We partition $H$ into clusters of diameter $D=O(\log n)$ capturing at least half
its edges~\cite{AP90}. Call a cluster \emph{common} to $i$ and $j$ if it contains
an edge assigned to each demand. Let $A$ and $B$ be the first and last common
clusters encountered along $P_i$ from $s_i$ to $t_i$. In the argument above,
take $x,x'$ in $A$ and $y,y'$ in $B$.

The two extreme clusters $A$ and $B$ determine the direction we expect the paths to follow relative to one another \emph{in every common cluster}.
If $x'$ precedes $y'$ on $P_j$, we set $\sigma_{ij}=+1$ and expect each step along $P_i$ toward $t_i$ to take us one unit farther from $s_j$. If the order is reversed, we set $\sigma_{ij}=-1$ and expect each such step to take us one unit closer to $s_j$. We call a step \emph{backward} if it moves in the opposite direction or leaves the distance unchanged. We apply the same test to steps along $P_j$, measuring distance from $s_i$.

Consider two edges in a common cluster, one assigned to $i$ and the other
to $j$. Intuitively, the pair is \emph{exceptional} if either edge is backward.
For technical reasons, we also count as exceptional all \emph{local} pairs,
where either edge lies within $O(D)$ steps of an endpoint of its path segment. The proof hinges on comparing upper and lower bounds on the number of exceptional edge pairs.

Since the same two extreme clusters determine the direction throughout,
the bound of $4D$ backward steps on each segment holds \emph{over all common
clusters combined}. The endpoint regions contribute only $O(D)$ more steps.
A shortest path uses at most $D$ edges inside a cluster of diameter $D$, so
each such step has at most $D$ possible partners. This gives $O(D^2)$ exceptional
pairs per pair of demands and $O(p^2D^2)$ in total.

Moving to a lower bound on the number of exceptional pairs, the heart of the proof is to show that every sufficiently dense cluster
contains many exceptional pairs. Fix a cluster with $N$ vertices and $M$
edges, and write $d=M/N$. For $d$ sufficiently large we show that $\Omega(M)$ edges
each have $\Omega(d^2)$ exceptional partners. 

A difficulty is that the expected change in distance can be either $+1$ or $-1$. We show that these signs satisfy a strong consistency property. For any three edges in the same cluster whose pairs are all nonexceptional, the product of their three signs is $+1$. Unless the cluster already contains $\Omega(M^2)$ exceptional pairs, this property allows us to retain $\Omega(M)$ edges among which every nonexceptional pair has positive sign.

We further extract a bipartite subgraph with left side $L$, right side $R$, and $\Omega(M)$ edges, each directed from $L$ to $R$ in the orientation induced by its assigned demand. Thus, for every nonexceptional pair in this subgraph, traversing either edge increases the distance from the source of the other demand by one.

Fix an edge $e=u\to v$ in this subgraph, let $s$ be the source of its assigned
demand, and write $\beta=\operatorname{dist}(s,u)$. We define a cut by placing
all vertices of $L$ within distance $\beta$ of $s$ and all vertices of $R$ within
distance $\beta+1$ of $s$ on one side, and all remaining vertices on the other.
The two thresholds differ by exactly one, so any edge along which the distance
from $s$ increases by one has both endpoints on the same side of the cut.
Thus every edge crossing the cut forms an exceptional pair with $e$.

All neighbors of $u$ in the bipartite subgraph lie on the first side.
All neighbors of $v$ other than $u$ lie on the other side, since a second
predecessor of $v$ would give a shortest path avoiding $e$. This is where minimality enters. For high-degree endpoints
the cut therefore has $\Omega(d)$ vertices on each side. By first splitting along
sparse cuts of this type, we retain $\Omega(M)$ edges in pieces where every such
cut crosses $\Omega(d^2)$ edges.

Thus a dense cluster contributes $\Omega(M^3/N^2)$ exceptional pairs.
Summing over clusters and applying H\"older's inequality gives, for $m=|E(H)|$
larger than a sufficiently large constant times $n$,
\[
  \Omega(m^3/n^2)\ \le\ \#\{\text{exceptional pairs}\}\ \le\ O(p^2\log^2 n).
\]
Rearranging gives the theorem.
\ifdefined\IntroductionPreview
\expandafter\enddocument
\fi

\paragraph{AI Use.}
We worked with AI from the outset of this project, including in the
development of the central ideas of our proof. Our initial work with AI
led to an improvement over the bounds of~\cite{BodwinVassilevska16,CCTY26}
through a more refined choice of the ball radii. This approach, however,
still relied on large-radius balls and a reduction to a small set of
nearby sources. We came to believe that we had pushed this local approach
to its limit and that further progress would require a more global
perspective.

Guided by this intuition, we set out to develop an argument that exploits
the interactions between demand paths across multiple balls while
restricting their radii to $O(\log n)$. Through an extensive exchange
with Astra~6.2, in which we repeatedly imposed this restriction and
explored ways to overcome the resulting obstacles, we arrived at the
counting argument at the heart of our main result. We subsequently
simplified the argument and rewrote the proof in its entirety.
We also used AI to assist with the exposition.
The authors take full responsibility for the contents of this paper.

\section{Bounding the Size of Inclusion-Minimal Preservers}

Let $G$ be an undirected, unweighted graph on $n$ vertices, and let
$P=\{(s_i,t_i)\}_{i=1}^p$ be a set of demand pairs. Fix an
inclusion-minimal distance preserver $H$ for $(G,P)$. Unless otherwise
specified, all distances are measured in $H$. We may assume without
loss of generality that $H$ is connected, as we can otherwise apply
the argument to each connected component separately and sum the
resulting bounds.

The proof of Theorem~\ref{thm:main} hinges on bounding the number of
certain pairs of edges in $H$, which we call \emph{exceptional}.
We show that each pair of demands accounts for few exceptional edge
pairs, whereas every sufficiently dense cluster in our partition
contains many. Comparing these two bounds yields the desired upper
bound on the density of $H$.

\subsection{Required edges and the cluster partition}
We say that demand $i$ \emph{requires} an edge $e$ if $\dist_{H-e}(s_i,t_i) > \dist_H(s_i,t_i)$. Equivalently, every shortest $s_i-t_i$ path in $H$ uses $e$. Each edge is required by at least one demand, since removing it increases at least one demanded distance. Assign each edge to one such demand, and let $F_i$ be the set of edges assigned to demand $i$. Fix a shortest path $P_i \subseteq H$ from $s_i$ to $t_i$ for each demand. Orient an edge assigned to $i$ along $P_i$. Write $d_i(w) = \dist_H(s_i, w)$. For $x,y\in P_i$, we say that $x$ precedes $y$ on $P_i$ if $d_i(x)<d_i(y)$.

For $x,y\in P_i$, let $P_i[x,y]$ denote the subpath of $P_i$ from $x$ to $y$, traversed in either direction. Since $P_i$ is a shortest path, $|P_i[x,y]|=\dist(x,y)=|d_i(y)-d_i(x)|$.

\begin{claim}\label{clm:unique-neighbor}
Let $u\to v$ be an edge assigned to demand $i$. Then $u$ is the unique neighbor of $v$ at distance $d_i(v)-1$ from $s_i$. In particular, $d_i(w)\ge d_i(v)$ for every neighbor $w\ne u$ of $v$.
\end{claim}
\begin{proof}
We have $d_i(v)=d_i(u)+1$, and every neighbor of $v$ is at distance at least $d_i(u)$ from $s_i$. If some neighbor $w\ne u$ satisfied $d_i(w)=d_i(u)$, a shortest path from $s_i$ to $w$, followed by the edge $(w,v)$ and $P_i[v,t_i]$, would give a shortest $s_i$--$t_i$ path avoiding $(u,v)$, contradicting the fact that demand $i$ requires $(u,v)$.
\end{proof}

\smallskip\noindent\textbf{The cluster partition.}
The following standard decomposition follows from the partial-cover lemma of Awerbuch and Peleg \cite[Lemma~3.2]{AP90}.

\begin{lemma}\label{lem:cluster-partition}
There is a partition $\mathcal C$ of $V(H)$ into clusters of diameter $O(\log n)$ in $H$ such that at least half the edges of $H$ have both endpoints in the same cluster.
\end{lemma}

Fix such a partition $\mathcal C$ and let $D=O(\log n)$ be an upper bound on the diameters of its clusters. For each $C\in\mathcal C$, write $E_C=E(H[C])$, $M_C=|E_C|$, and $N_C=|C|$. We have
\begin{equation}\label{eq:cluster-properties}
    \sum_{C\in\mathcal C} M_C\ge \tfrac12|E(H)|,\qquad
    \sum_{C\in\mathcal C} N_C=n,\qquad
    |F_i\cap E_C|\le D \quad\text{for all }i,C.
\end{equation}
The last inequality follows since $P_i$ is a shortest path and the distance between its first and last vertices in $C$ is at most $D$.

\subsection{Classifying edge pairs}

We define a sign $\sigma_{ij}$, for every pair of demands $i$ and $j$, indicating whether we expect their shortest paths $P_i,P_j \subseteq H$ to proceed in the same direction or in opposite directions. We will bound the total number of edge pairs inconsistent with their respective signs.

\begin{definition}\label{def:sign}
Fix two demands $i\le j$. A cluster $C\in\mathcal C$ is \emph{common} to $i$ and $j$ if $E_C\cap F_i\ne\varnothing$ and $E_C\cap F_j\ne\varnothing$. Suppose first that $i$ and $j$ have a common cluster.
\begin{itemize}
    \item Among the vertices of $P_i$ in clusters common to $i$ and $j$, let $a_{ij}$ be the closest to $s_i$ and $b_{ij}$ the closest to $t_i$. Let $A_{ij}=A_{ji}$ be the cluster containing $a_{ij}$ and $B_{ij}=B_{ji}$ the cluster containing $b_{ij}$. Set $I_{ij}=P_i[a_{ij},b_{ij}]$.
    \item If $i\ne j$, choose any $a_{ji}\in P_j\cap A_{ij}$ and $b_{ji}\in P_j\cap B_{ij}$, taking $a_{ji}=b_{ji}$ if $A_{ij}=B_{ij}$. Set $I_{ji}=P_j[a_{ji},b_{ji}]$. We call $a_{ij}$ and $a_{ji}$ \emph{matched endpoints}, and likewise $b_{ij}$ and $b_{ji}$. Matched endpoints are at distance at most $D$.
    \item Define the \emph{sign} of the demand pair by
    \[
    \sigma_{ij}=\sigma_{ji}=
    \begin{cases}
        +1 & \text{if } d_j(a_{ji})\le d_j(b_{ji}),\\
        -1 & \text{otherwise}.
    \end{cases}
    \]
\end{itemize}
If $i$ and $j$ have no common cluster, set $\sigma_{ij}=\sigma_{ji}=+1$.
\end{definition}

\begin{figure}[htbp]
    \centering
    \includegraphics[width=0.9\linewidth]{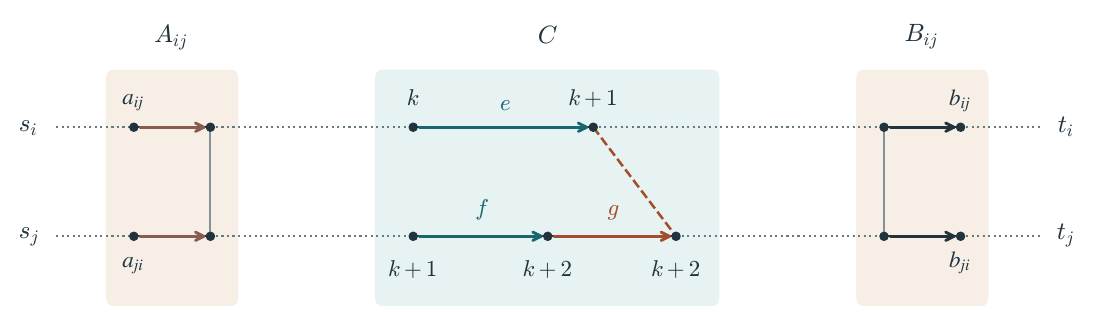}
    \caption{Both paths visit $A_{ij}$ before $B_{ij}$, so $\sigma_{ij}=+1$. The two highlighted edges in $A_{ij}$ form a local pair. In $C$, the labels are distances from $s_i$. 
    The distance from $s_i$ increases by one along $f$, and the distance from $s_j$ increases by one along $e$. Thus $f$ is $(j,i)$-forward and $e$ is $(i,j)$-forward, so $\{e,f\}$ is a forward pair.
    The edge $g$ starts at distance $k+2$, and the dashed diagonal reaches its endpoint in one step from a vertex at distance $k+1$. Thus the distance from $s_i$ cannot increase by one along $g$, so $g$ is $(j,i)$-backward and $\{e,g\}$ is a backward pair.}
    \label{fig:edge-pair-types}
\end{figure}

The sign $\sigma_{ij}$ tells us how the distance from $s_j$ should change along an edge of $P_i$ oriented toward $t_i$. For a positive sign we expect this distance to increase by one, and for a negative sign we expect it to decrease by one.
\begin{definition}
Fix demands $i,j$. For an edge $e\in E(P_i)$, oriented as $u\to v$ with $d_i(u)<d_i(v)$, write $\Delta_j(e)=d_j(v)-d_j(u)$. We say that $e$ is
\begin{itemize}
    \item \emph{$(i,j)$-forward} if $\Delta_j(e)=\sigma_{ij}$,
    \item \emph{$(i,j)$-backward} otherwise.
\end{itemize}

Now fix $i\le j$ and a cluster $C$ common to them. Let $(e,f)\in E_C\times E_C$ with $e\ne f$, $e\in F_i$, and $f\in F_j$. Write $e=u_e\to v_e$ and $f=u_f\to v_f$ in their assigned orientations. We define the sign of $\{e,f\}$ to be $\sigma_{ij}$.
The pair $\{e,f\}$ is
\begin{itemize}
    \item \emph{local} if $\min\{\dist(u_e,a_{ij}),\dist(u_e,b_{ij})\}\le 8D$ or $\min\{\dist(u_f,a_{ji}),\dist(u_f,b_{ji})\}\le 8D$;
    \item \emph{forward} if it is non-local, $e$ is $(i,j)$-forward, and $f$ is $(j,i)$-forward;
    \item \emph{backward} otherwise.
\end{itemize}
We call local and backward pairs \emph{exceptional}.
\end{definition}
Figure~\ref{fig:edge-pair-types} illustrates the resulting classification of edge pairs for two demands with positive sign.

We next bound the number of exceptional pairs from above in Section~\ref{sec:upper-bound-exc} and from below in Section~\ref{sec:lower-bound-exc}. Comparing these two bounds yields the desired size guarantee for $H$.

\subsection{Upper bound on the number of exceptional edge pairs}\label{sec:upper-bound-exc}

We start by claiming that the edges $e,f$ of a non-local pair $\{e,f\}$ cannot be too close to the borders of their respective shortest paths. Recalling the definition of the internal path segments $I_{ij}$ and $I_{ji}$ from Def. \ref{def:sign}, we have:

\begin{claim}\label{clm:nonlocal-interior}
Fix two demands $i<j$ and a cluster $C$ common to them. Let $e\in E_C\cap F_i$ and $f\in E_C\cap F_j$. If $\{e,f\}$ is non-local, then $e\in E(I_{ij})$ and $f\in E(I_{ji})$.
\end{claim}
\begin{proof}
Write $e=u_e\to v_e$ and $f=u_f\to v_f$ in their assigned orientations. By Definition~\ref{def:sign}, $u_e\in I_{ij}$.

We show that $u_f\in I_{ji}$. Since $\dist(u_e,u_f)\le D$ and matched endpoints are at distance at most $D$, the triangle inequality gives
\[
\begin{aligned}
\dist(a_{ji},u_f)+\dist(u_f,b_{ji})
&\le \dist(a_{ij},u_e)+\dist(u_e,b_{ij})+4D\\
&=|I_{ij}|+4D\le |I_{ji}|+6D.
\end{aligned}
\]
Suppose $u_f\notin I_{ji}$, and let $z$ be the endpoint of $I_{ji}$ nearer to $u_f$. Since $P_j$ is a shortest path,
\[
\dist(a_{ji},u_f)+\dist(u_f,b_{ji})
=|I_{ji}|+2\dist(u_f,z).
\]
Thus $\dist(u_f,z)\le 3D$, contradicting non-locality. Hence $u_f\in I_{ji}$.

By non-locality, $u_e$ and $u_f$ are each at distance greater than $8D$ from both endpoints of their respective intervals. Hence $e\in E(I_{ij})$ and $f\in E(I_{ji})$.
\end{proof}

\begin{figure}[htbp]
    \centering
    \includegraphics[width=0.8\linewidth]{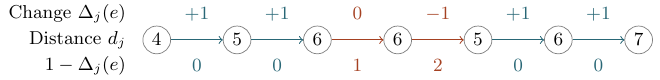}
    \caption{An example on $I_{ij}$ with $\sigma_{ij}=+1$. The blue edges are $(i,j)$-forward and have $\Delta_j(e)=1$, so each contributes zero to the sum. The two red edges are $(i,j)$-backward and have increments $0$ and $-1$, so they contribute $1$ and $2$, respectively. Thus $\sum_{e\in E(I_{ij})}(1-\Delta_j(e))=3$ bounds the number of $(i,j)$-backward edges, which here is two.}
    \label{fig:exceptional-edge-loss}
    \end{figure}

Our argument for bounding the number of backward pairs is inspired by the nearby-sources argument of~\cite{BodwinVassilevska16,CCTY26}. Here, instead of requiring the sources to be close, we exploit the fact that the two paths come close at both endpoints of their respective intervals.
\begin{lemma}\label{lem:exception-ub}
    There are at most $O(D^2p^2)$ exceptional edge pairs.
\end{lemma}
\begin{proof}
    We show that for any pair of demands $i\le j$, there are $O(D^2)$ exceptional edge pairs assigned to $i$ and $j$. Fix $i\le j$. If there is no common cluster, these demands contribute no edge pairs, so assume they have a common cluster.

    \smallskip\noindent\emph{Local pairs.}
    Since $P_i$ is a shortest path, there are $O(D)$ vertices of $P_i$ within distance $8D$ of $a_{ij}$ or $b_{ij}$. Each is the starting vertex of at most one edge of $F_i$. The analogous bound holds for $P_j$. Thus there are $O(D)$ choices for an edge satisfying the locality condition, and by~\eqref{eq:cluster-properties}, each such edge has at most $D$ possible partners assigned to the other demand in its cluster. This gives $O(D^2)$ local pairs.

    \smallskip\noindent\emph{Backward pairs.}
    Since $\sigma_{ii}=+1$, every edge of $P_i$ is $(i,i)$-forward. Thus every non-local pair assigned to the same demand is forward, so it suffices to count backward pairs for $i<j$.
    By Claim~\ref{clm:nonlocal-interior}, every backward pair $\{e,f\}$ with $e\in F_i$ and $f\in F_j$ satisfies $e\in E(I_{ij})$ and $f\in E(I_{ji})$. We first bound the number of $(i,j)$-backward edges in $I_{ij}$.
    
    Define $\phi(w)=\sigma_{ij}d_j(w)$. By Definition~\ref{def:sign}, and since $P_j$ is a shortest path, $\phi(b_{ji})-\phi(a_{ji})=|I_{ji}|$. Since $|\phi(x)-\phi(y)|\le\dist(x,y)$ and $\dist(a_{ij},a_{ji}),\dist(b_{ij},b_{ji})\le D$, we obtain
    \begin{equation}\label{eq:phi-increase}
    \phi(b_{ij})-\phi(a_{ij})\ge \phi(b_{ji})-\phi(a_{ji})-2D=|I_{ji}|-2D\ge |I_{ij}|-4D,
    \end{equation}
    where the last inequality uses $|I_{ij}|\le |I_{ji}|+2D$.
    
    For each edge $e=u\to v$ of $I_{ij}$ oriented toward $t_i$, we have
    $\phi(v)-\phi(u)=\sigma_{ij}\Delta_j(e)\in\{-1,0,1\}$.
    The edge $e$ is $(i,j)$-forward exactly when $\sigma_{ij}\Delta_j(e)=1$. Thus each $(i,j)$-backward edge contributes at least one to the sum below, as illustrated in Figure~\ref{fig:exceptional-edge-loss}. Hence
    \[
    \begin{aligned}
    \#\{\text{$(i,j)$-backward edges in } I_{ij}\}
    &\le \sum_{e\in E(I_{ij})}(1-\sigma_{ij}\Delta_j(e))\\
    &= |I_{ij}| - \sum_{(u\to v) \in E(I_{ij})} \bigl(\phi(v)-\phi(u)\bigr) \\
    &= |I_{ij}|-\bigl(\phi(b_{ij})-\phi(a_{ij})\bigr)
    \le 4D,
    \end{aligned}
    \]
    where the last inequality follows from~\eqref{eq:phi-increase}. Applying the same argument to $I_{ji}$, oriented toward $t_j$, with $\sigma_{ij}d_i$ in place of $\phi$, gives at most $4D$ $(j,i)$-backward edges. Every backward pair contains one of these edges in $F_i\cap E(I_{ij})$ or $F_j\cap E(I_{ji})$, and each such edge has $O(D)$ possible partners assigned to the other demand in its cluster. This gives $O(D^2)$ backward pairs for $i,j$. Including the local pairs and summing over all $i\le j$ gives $O(D^2p^2)$ exceptional pairs.
\end{proof}

\subsection{Lower bound on the number of exceptional edge pairs}\label{sec:lower-bound-exc}
In this subsection, we derive a lower bound on the number of exceptional
edge pairs in a cluster in terms of its number of vertices and edges.
Summing this bound over all clusters and combining it with the upper
bound from the previous subsection yields Theorem~\ref{thm:main}.

A key technical ingredient in our proof is the \emph{three-sign lemma},
stated below. While forward pairs may have either sign, our lower bound
argument requires all forward pairs under consideration to have positive
sign. The three-sign lemma establishes a strong consistency property
among the signs of any three pairwise forward edges. We exploit this
property to show that whenever a cluster contains sufficiently many
forward pairs, we can retain a constant fraction of its edges while
ensuring that every remaining forward pair has positive sign.

\begin{lemma}\label{lem:three-sign}
    For three distinct edges in the same cluster assigned to $i,j,k$, if all three edge pairs are forward, then $\sigma_{ij}\sigma_{jk}\sigma_{ki} = +1$.
\end{lemma}
\begin{proof}
If two demands coincide, the claim follows from $\sigma_{ii}=+1$ and the symmetry of the signs. Assume the demands are distinct. Write the three edges as $u_i\to v_i$, $u_j\to v_j$, and $u_k\to v_k$, and let $C$ be the cluster containing them. Since all three pairs are forward and hence non-local, Claim~\ref{clm:nonlocal-interior} gives $u_i\in I_{ij}\cap I_{ik}$, and similarly for $u_j$ and $u_k$. Let
\[
r_i=\min\{\dist(u_i,a_{ij}),\dist(u_i,b_{ij}),\dist(u_i,a_{ik}),\dist(u_i,b_{ik})\}.
\]
Define $r_j,r_k$ analogously and set $r=\min\{r_i,r_j,r_k\}$. Since all three pairs are non-local, $r>8D$.

Suppose for contradiction that $\sigma_{ij}\sigma_{jk}\sigma_{ki}=-1$.

\smallskip\noindent\emph{The special case.}
Suppose that
\[
i<j<k,\qquad r=\dist(u_i,a_{ij}),\qquad
\sigma_{ij}=\sigma_{ik}=+1,\qquad \sigma_{jk}=-1.
\]

\begin{figure}[htbp]
\centering
\includegraphics[width=0.85\linewidth]{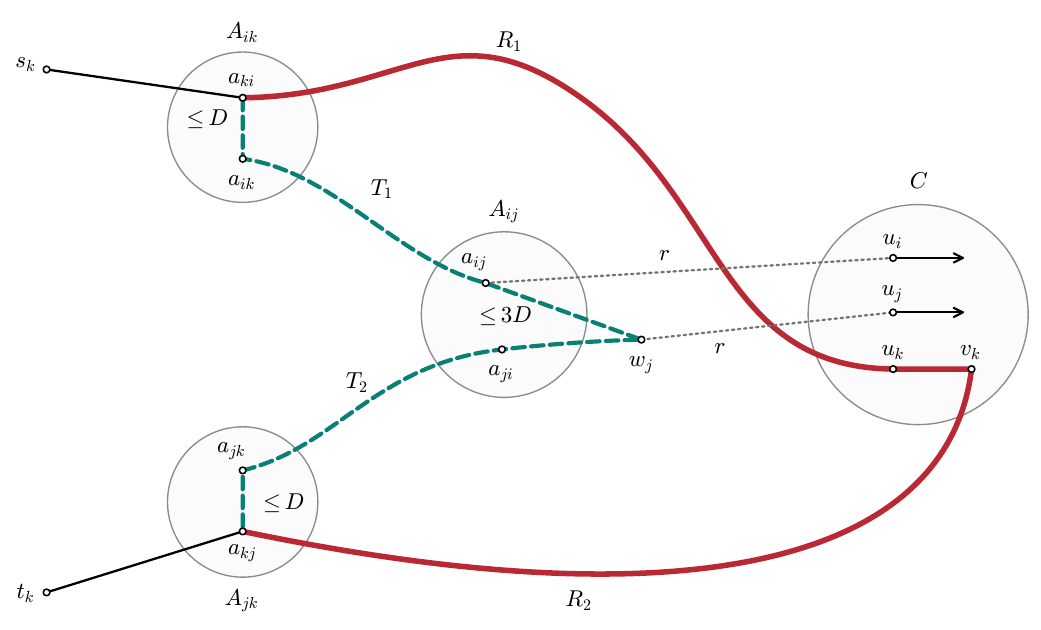}
\caption{The solid red subpath of $P_k$ passes through $u_k$ and has length $R_1+R_2$. The dashed turquoise shortcut uses $P_i[a_{ik},a_{ij}]$ and $P_j[w_j,a_{jk}]$, of lengths $T_1$ and $T_2$, joined by a path of length at most $3D$ from $a_{ij}$ to $w_j$. Each connection to $P_k$ has length at most $D$, so the shortcut has length at most $T_1+T_2+5D$. The dotted subpaths from $a_{ij}$ to $u_i$ and from $w_j$ to $u_j$ each have length $r$.}
\label{fig:sign-product-shortcut}
\end{figure}

The signs give the following orders along the three paths:
\[
\begin{array}{ll}
P_i: & a_{ij} \text{ and } a_{ik} \text{ both precede } u_i,\\
P_j: & a_{ji} \text{ and } a_{jk} \text{ both precede } u_j,\\
P_k: & a_{ki} \text{ precedes } u_k \text{ precedes } a_{kj}.
\end{array}
\]
Set $R_1=\dist(a_{ki},u_k)$ and $R_2=\dist(u_k,a_{kj})$. Since $P_k$ is a shortest path, $\dist(a_{ki},a_{kj})=R_1+R_2$. We construct an alternative $s_k$--$t_k$ path by replacing the subpath $P_k[a_{ki},a_{kj}]$ with a shorter $a_{ki}-a_{kj}$ path, yielding a contradiction.

Let $w_j$ be the vertex $r$ steps before $u_j$ on $P_j$. By the choice of $r$, $\dist(a_{ji},u_j)\ge r$ and $\dist(a_{jk}, u_j)\ge r$, so $w_j\in  P_j[a_{ji},u_j] \cap P_j[a_{jk},u_j]$. Since $u_i,u_j\in C$ and $a_{ij},a_{ji}\in A_{ij}$,
\[
\begin{aligned}
\dist(a_{ji},w_j) &= \dist(a_{ji},u_j)-r \le \dist(a_{ji},a_{ij})+\dist(u_i,u_j) \le 2D,\\
\dist(a_{ij},w_j) &\le \dist(a_{ij},a_{ji})+\dist(a_{ji},w_j) \le 3D.
\end{aligned}
\]

Let $\Pi[x,y]$ be an arbitrary shortest $x$--$y$ path in $H$. Set $T_1=|P_i[a_{ik},a_{ij}]|$ and $T_2=|P_j[w_j,a_{jk}]|$. Our alternative $a_{ki}-a_{kj}$ path is given by
\[
Q = 
\underbrace{\Pi[a_{ki},a_{ik}]}_{\le D}
\circ \underbrace{P_i[a_{ik},a_{ij}]}_{T_1}
\circ \underbrace{\Pi[a_{ij},w_j]}_{\le 3D}
\circ \underbrace{P_j[w_j,a_{jk}]}_{T_2}
\circ \underbrace{\Pi[a_{jk},a_{kj}]}_{\le D}.
\]

Figure~\ref{fig:sign-product-shortcut} shows this alternative path in turquoise and the subpath $P_k[a_{ki},a_{kj}]$ in red. Since $a_{ki},a_{ik}\in A_{ik}$ and $a_{jk},a_{kj}\in A_{jk}$, we have $|\Pi[a_{ki},a_{ik}]|,|\Pi[a_{jk},a_{kj}]|\le D$. Together with the bound $|\Pi[a_{ij},w_j]|\le 3D$ above, this gives $|Q|\le T_1+T_2+5D$. Thus it suffices to show that $T_1+T_2+5D<R_1+R_2$.

By the choice of $r$, $a_{ij}\in P_i[a_{ik},u_i]$. Likewise, $w_j\in P_j[a_{jk},u_j]$. Since $P_i$ and $P_j$ are shortest paths,
\[
\begin{aligned}
T_1+r &= \dist(a_{ik},u_i) \le \dist(a_{ik},a_{ki})+R_1+\dist(u_k,u_i) \le R_1+2D,\\
T_2+r &= \dist(a_{jk},u_j) \le \dist(a_{jk},a_{kj})+R_2+\dist(u_k,u_j) \le R_2+2D.
\end{aligned}
\]
Hence
\[
|Q|\le T_1+T_2+5D\le R_1+R_2+9D-2r<R_1+R_2,
\]
where the last strict inequality follows from $r>8D$, giving a contradiction.

\smallskip\noindent\emph{The general case.}
Relabel the demands $i,j,k$ (no longer assuming $i<j<k$) so that $r=\dist(u_i,x_i)$ for an endpoint $x_i\in\{a_{ij},b_{ij}\}$ of $I_{ij}$. Let $x_j$ be the endpoint of $I_{ji}$ matched to $x_i$, and let $w_j$ be the vertex of $P_j[u_j,x_j]$ at distance $r$ from $u_j$. As above, $\dist(x_i,w_j)\le 3D$.

Let $y_i$ be the unique endpoint of $I_{ik}$ satisfying $x_i\in P_i[u_i,y_i]$, and let $z_j$ be the unique endpoint of $I_{jk}$ satisfying $w_j\in P_j[u_j,z_j]$. These endpoints exist since $u_i$ and $u_j$ lie inside their respective intervals, at distance at least $r$ from either endpoint. Let $y_k$ and $z_k$ be the endpoints of $I_{ki}$ and $I_{kj}$ matched to $y_i$ and $z_j$, respectively. In the case above, $(x_i,y_i)=(a_{ij},a_{ik})$, $(x_j,z_j)=(a_{ji},a_{jk})$, and $(y_k,z_k)=(a_{ki},a_{kj})$.

\begin{figure}[htbp]
    \centering
    \includegraphics[width=0.95\linewidth]{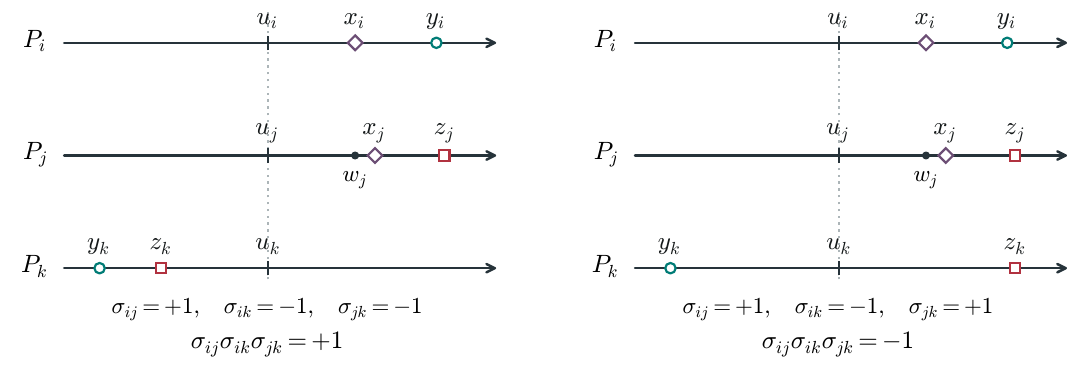}
    \caption{Matching symbols indicate matched endpoints. The two panels differ only in the position of $z_k$. In both, $x_i$ follows $u_i$ and $x_j$ follows $u_j$, so $\sigma_{ij}=+1$. Also, $y_i$ follows $u_i$ while $y_k$ precedes $u_k$, so $\sigma_{ik}=-1$. On the left, $z_k$ precedes $u_k$, giving $\sigma_{jk}=-1$ and sign product $+1$. On the right, $z_k$ follows $u_k$, giving $\sigma_{jk}=+1$ and sign product $-1$. In this case, $u_k\in P_k[y_k,z_k]$.}
    \label{fig:three-sign-endpoint-order2}
\end{figure}

We claim that $u_k\in P_k[y_k,z_k]$. Suppose first that both $y_k$ and $z_k$ precede $u_k$ on $P_k$, as illustrated in the left panel of Figure~\ref{fig:three-sign-endpoint-order2}. Thus $y_k$ and $z_k$ are the earlier endpoints of their respective intervals. By Definition~\ref{def:sign}, a positive sign matches earlier endpoints to earlier endpoints, and a negative sign matches earlier endpoints to later endpoints. Hence
\[
\sigma_{ik}=+1 \iff y_i \text{ precedes } u_i,
\qquad
\sigma_{jk}=+1 \iff z_j \text{ precedes } u_j.
\]
Since $x_i\in P_i[u_i,y_i]$, $x_i$ precedes $u_i$ exactly when $y_i$ does. Similarly, since $w_j\in P_j[u_j,x_j]\cap P_j[u_j,z_j]$, $x_j$ precedes $u_j$ exactly when $z_j$ does.

Since $x_i$ and $x_j$ are matched endpoints, $\sigma_{ij}=+1$ if and only if $x_i$ and $x_j$ both precede or both follow $u_i$ and $u_j$, respectively. Thus $\sigma_{ij}=+1$ if and only if $\sigma_{ik}=\sigma_{jk}$, giving $\sigma_{ij}=\sigma_{ik}\sigma_{jk}$ and hence $\sigma_{ij}\sigma_{jk}\sigma_{ki}=+1$, contradicting our assumption.
If both $y_k$ and $z_k$ follow $u_k$, the same argument applies with ``follows'' in place of ``precedes.'' Hence $u_k\in P_k[y_k,z_k]$.

We now construct the alternative $y_k-z_k$ path. Set $R_1=\dist(y_k,u_k)$ and $R_2=\dist(u_k,z_k)$. Since $u_k \in P_k[y_k,z_k]$ and $P_k$ is a shortest path, $R_1+R_2=\dist(y_k,z_k)$. Set $T_1=|P_i[y_i,x_i]|$ and $T_2=|P_j[w_j,z_j]|$. Consider the alternative path
\[
Q = 
\underbrace{\Pi[y_k,y_i]}_{\le D}
\circ \underbrace{P_i[y_i,x_i]}_{T_1}
\circ \underbrace{\Pi[x_i,w_j]}_{\le 3D}
\circ \underbrace{P_j[w_j,z_j]}_{T_2}
\circ \underbrace{\Pi[z_j,z_k]}_{\le D}.
\]
As above, $T_1+r\le R_1+2D$ and $T_2+r\le R_2+2D$, so $|Q|\le R_1+R_2+9D-2r<\dist(y_k,z_k)$, a contradiction.
\end{proof}

\begin{corollary}\label{cor:all-positive}
If a cluster contains $M$ edges and at least $cM^2$ forward pairs, for some $c>0$, then it contains a set of at least $cM$ edges in which every forward pair has positive sign.
\end{corollary}
\begin{proof}
Each forward pair is counted at both of its edges, so on average an edge forms a forward pair with at least $2cM$ other edges. Choose an edge $e$ with at least this many forward partners, and let $F_e$ be the set of these partners. Split $F_e$ into $F_e^+$ and $F_e^-$ according to the sign of the pair with $e$. Let $F$ be the larger of the two sets, so $|F|\ge |F_e|/2\ge cM$.

Let $\{f,g\}$ be any forward pair in $F$. The pairs $\{e,f\}$ and $\{e,g\}$ are both forward and have the same sign. Their signs therefore multiply to $+1$, so Lemma~\ref{lem:three-sign} gives that $\{f,g\}$ has positive sign.
\end{proof}

To establish the lower bound, we use cuts to identify exceptional edge
pairs. For each edge $e$, the next lemma gives a cut whose crossing
edges form exceptional pairs with $e$. Moreover, the cut separates
the neighbors of the two endpoints of $e$, excluding the endpoints
themselves. We exploit this separation to show that, in every
sufficiently dense cluster, a constant fraction of the edges have
many exceptional partners.

\begin{figure}[htbp]
\centering
\includegraphics[width=0.65\linewidth]{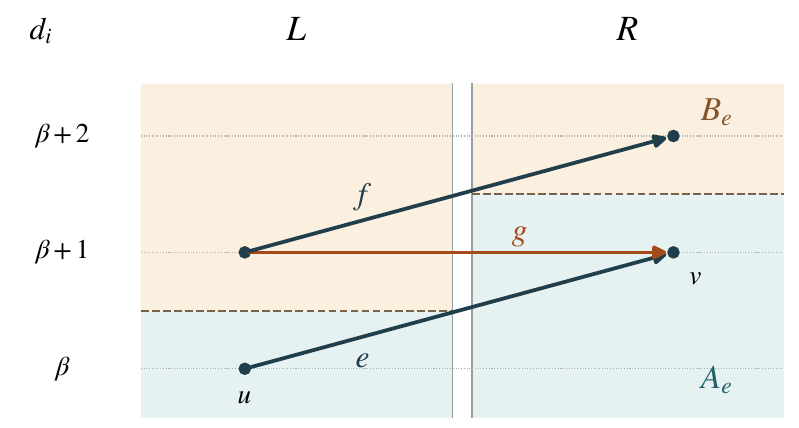}
\caption{Every edge of $F$ forming a forward pair with $e$ is parallel to $e$ in this picture: from $L$ to $R$, it rises by one distance level. The boundary between $A_e$ and $B_e$ rises by one level too, so a forward edge stays on whichever side it starts. Here $e$ stays in $A_e$ and its forward partner $f$ stays in $B_e$. The horizontal edge $g$ crosses from $B_e$ to $A_e$, so $\{e,g\}$ is exceptional.}
\label{fig:exceptional-pair-cut}
\end{figure}

\begin{lemma}\label{lem:exceptional-cut}
Let $(L,R)$ be a partition of a cluster $C$, and let $F\subseteq E_C$ consist of edges directed from $L$ to $R$. Write $N_F(w)$ for the set of neighbors of $w$ in the undirected graph $(C,F)$. Suppose every forward pair in $F$ has positive sign. For every $e=u\to v\in F$, there is a cut $(A_e,B_e)$ of $C$ such that
\[
N_F(u)\subseteq A_e,
\qquad
N_F(v)\setminus\{u\}\subseteq B_e,
\]
and every edge of $F$ crossing $(A_e,B_e)$ forms an exceptional pair with $e$.
\end{lemma}
\begin{proof}
    Fix $e=u\to v\in F$ assigned to demand $i$, and let $\beta=d_i(u)$. Define
    \[
    A_e=\{w\in L:d_i(w)\le\beta\}\cup\{w\in R:d_i(w)\le\beta+1\}, \qquad B_e=C\setminus A_e.
    \]
    Figure~\ref{fig:exceptional-pair-cut} illustrates this cut. As $u\in L$, every $w\in N_F(u)$ lies in $R$ and satisfies $d_i(w)\le d_i(u)+1=\beta+1$, so $w\in A_e$. As $v\in R$, every $w\in N_F(v)\setminus\{u\}$ lies in $L$ and, by Claim~\ref{clm:unique-neighbor}, satisfies $d_i(w)\ge d_i(v)=\beta+1$. Hence $w\in B_e$. Both endpoints of $e$ lie in $A_e$, since $d_i(u)=\beta$ and $d_i(v)=\beta+1$.
    
    Now suppose $f=u'\to v'\in F$ forms a forward pair with $e$. This pair has positive sign, so $d_i(v')=d_i(u')+1$. Since $u'\in L$ and $v'\in R$,
    \[
    u'\in A_e \iff d_i(u')\le\beta \iff d_i(v')\le\beta+1 \iff v'\in A_e.
    \]
    Thus every edge of $F$ crossing $(A_e,B_e)$ forms an exceptional pair with $e$.
\end{proof}

\begin{lemma}\label{lem:exception-lb}
    A cluster with $N$ vertices and $M \ge cN$ edges contains $\Omega(M^3/N^2)$ exceptional pairs, for a sufficiently large constant $c$.
\end{lemma}
\begin{proof}
If at least half of the edge pairs are exceptional, the cluster contains $\Omega(M^2)$ exceptional pairs, which suffices since $M\le N^2$. Otherwise, at least half of the pairs are forward. We filter the edges in three steps, keeping a constant fraction of the remaining edges at each step.

\begin{enumerate}
    \item \emph{Choose the partition $(L,R)$.}
    By Corollary~\ref{cor:all-positive}, there is a set of $\Omega(M)$ edges in which every forward pair has positive sign. By a standard probabilistic argument, there is a partition $(L,R)$ of the cluster for which at least a quarter of these edges go from $L$ to $R$. Let $F$ consist of these $L$-to-$R$ edges. Then $|F|=\Omega(M)$, and Lemma~\ref{lem:exceptional-cut} gives a cut $(A_e,B_e)$ for each $e\in F$.

    \item \emph{Split the cluster along sparse cuts.}
    Set $h=\lfloor |F|/(6N)\rfloor$. Since $|F|=\Omega(M)$ and $M\ge cN$, taking $c$ sufficiently large gives $h=\Theta(M/N)$. Start with the cluster as one piece. While some piece $U$ has a cut $(S,U\setminus S)$ with at least $h$ vertices on each side and fewer than $h^2$ edges of $F$ between the two sides, split $U$ into $S$ and $U\setminus S$ and discard the edges crossing this cut.

    Each final piece has at least $h$ vertices, so there are at most $N/h$ pieces and fewer than $N/h$ splits. Thus we discard at most $Nh$ edges and keep at least $|F|-Nh=\Omega(M)$ edges within the final pieces.

    \item \emph{Select edges with high-degree endpoints.}
    Measure each vertex's degree using the edges of $F$ in its final piece. At most $2Nh$ internal edges are incident to a vertex of degree less than $2h$. Keeping only edges whose endpoints both have degree at least $2h$ therefore leaves at least $|F|-3Nh\ge |F|/2=\Omega(M)$ choices for $e$.
\end{enumerate}

Fix such an edge $e=u\to v$ in a piece $U$. By Lemma~\ref{lem:exceptional-cut},
\[
|A_e\cap U|\ge |N_F(u)\cap U|\ge 2h,\qquad
|B_e\cap U|\ge |N_F(v)\cap U|-1\ge 2h-1\ge h.
\]
By the stopping rule, at least $h^2$ edges of $F$ in $U$ cross this cut. Each forms an exceptional pair with $e$. Since each unordered pair is counted at most twice, the cluster contains at least $|F|h^2/4=\Omega(M^3/N^2)$ exceptional pairs.
\end{proof}

\begin{proof}[Proof of Theorem~\ref{thm:main}]
Call a cluster $C$ dense if $M_C\ge cN_C$, where $c$ is the constant from Lemma~\ref{lem:exception-lb}, and let $\mathcal D$ be the set of dense clusters. The remaining clusters together contain at most $cn$ edges, since the clusters form a vertex partition.

By Lemma~\ref{lem:exception-lb}, each dense cluster $C$ contains $\Omega(M_C^3/N_C^2)$ exceptional pairs. These pairs are distinct across clusters, so the global upper bound from Lemma~\ref{lem:exception-ub} gives
\[
\sum_{C\in\mathcal D}\frac{M_C^3}{N_C^2}=O(D^2p^2).
\]
By H\"older's inequality,
\[
\sum_{C\in\mathcal D} M_C
=\sum_{C\in\mathcal D} N_C^{2/3}\frac{M_C}{N_C^{2/3}}
\le \left(\sum_{C\in\mathcal D} N_C\right)^{2/3}
    \left(\sum_{C\in\mathcal D}\frac{M_C^3}{N_C^2}\right)^{1/3}
=O\bigl((npD)^{2/3}\bigr).
\]
Combining the bounds for the dense and remaining clusters and applying~\eqref{eq:cluster-properties}, we obtain
\[
|E(H)|\le 2\sum_{C\in\mathcal C}M_C
=O\bigl(n+(npD)^{2/3}\bigr)
=O\bigl(n+(np\log n)^{2/3}\bigr).
\]
\end{proof}

\section{Application to pairwise additive spanners}\label{sec:pairwise-additive}

Let $G=(V,E)$ be an undirected, unweighted graph on $n$ vertices and let $P\subseteq V\times V$ be a set of $p$ demand pairs. A pairwise additive $+\beta$ spanner for $(G,P)$ is a subgraph $J\subseteq G$ satisfying $\dist_J(s,t)\le \dist_G(s,t)+\beta$ for every $(s,t)\in P$.

To prove Theorem~\ref{thm:pairwise-additive}, we first establish a general reduction from exact distance preservers to pairwise additive $+4$ spanners, and then apply it with the bound from Theorem~\ref{thm:main}. We use the following sampling lemma of Chen, Chen, Tan, and Yang~\cite{CCTY26}, specialized to exact distance preservation.

\begin{lemma}[{\cite[Lemma~34(ii)]{CCTY26}}]
\label{lem:pairwise-to-subsetwise}
For every $d\ge 1$, there exist a subgraph $J_0\subseteq G$ with $O(nd)$ edges and sets $R\subseteq V$ and $P'\subseteq P$ with $|R|\le p/d^2$ and $|P'|\ge p/2$, such that for any exact distance preserver $H$ for $R\times R$,
\[
  \dist_{J_0\cup H}(s,t)\le \dist_G(s,t)+4
  \qquad\text{for every }(s,t)\in P'.
\]
\end{lemma}

\begin{lemma}[From exact distance preservers to additive spanners]\label{lem:exact-to-plus4}
Suppose that every $n$-vertex unweighted undirected graph admits
an exact distance preserver with at most $g(n,q)$ edges for any set of
at most $q$ demand pairs.
Then every such graph admits a pairwise additive $+4$ spanner
for any $p$ demand pairs with
\[
O\left(\min_{d\ge 1}
\left\{nd+g\left(n,\left\lceil p^2/d^4\right\rceil\right)\right\}
\right) \mbox{~~edges.}
\]
\end{lemma}

\begin{proof}
Fix $d\ge 1$. We may assume that $d^4\ge p$, since otherwise the claim follows directly from the exact preserver bound.

We apply Lemma~\ref{lem:pairwise-to-subsetwise} iteratively. The key observation is that we can collect the auxiliary demand pairs generated throughout the process and construct a single exact preserver for all of them.

Let $P_i$ be the set of demands remaining at the beginning of round $i$, with $P_1=P$, and write $p_i=|P_i|$. In round $i$, set
\[
d_i=d(2p_i/p)^{1/4}\ge 1.
\]
Applying Lemma~\ref{lem:pairwise-to-subsetwise} to $P_i$ with parameter $d_i$ gives a subgraph $J_i$ with $O(nd_i)$ edges, a set $R_i$ of at most $p_i/d_i^2$ vertices, and a set $P'_i\subseteq P_i$ of at least $p_i/2$ demands that will be satisfied with additive error four upon adjoining any exact distance preserver for $R_i\times R_i$. Set $P_{i+1}=P_i\setminus P'_i$ and repeat until no demands remain.

Since the number of remaining demands decreases geometrically,
\[
\sum_i |E(J_i)|
= O\left(nd\sum_i (p_i/p)^{1/4}\right)
= O(nd).
\]
Let $Q=\bigcup_i (R_i\times R_i)$ be the set of all auxiliary demands. We have
\[
|Q|\le \sum_i \frac{p_i^2}{d_i^4}
=\frac{p}{2d^4}\sum_i p_i
\le \frac{p^2}{d^4}.
\]
Finally, let $H$ be an exact distance preserver for $Q$ with at most $g(n,\lceil p^2/d^4\rceil)$ edges. Since $R_i\times R_i\subseteq Q$ for every $i$, Lemma~\ref{lem:pairwise-to-subsetwise} guarantees that $J_i\cup H$ satisfies every demand in $P'_i$ with additive error four. As $\bigcup_i P'_i=P$, the graph $H\cup\bigcup_i J_i$ is a pairwise additive $+4$ spanner with the claimed number of edges.
\end{proof}

\begin{proof}[Proof of Theorem~\ref{thm:pairwise-additive}]
Applying Lemma~\ref{lem:exact-to-plus4} with the bound from Theorem~\ref{thm:main} gives a pairwise additive $+4$ spanner with
\[
\tO\left(nd+\left(\frac{np^2}{d^4}\right)^{2/3}\right)
\]
edges for every $d\ge 1$. Setting $d=\max\{1,(p^4/n)^{1/11}\}$ gives the claimed bound.
\end{proof}

\bibliographystyle{alpha}
\bibliography{main}

\end{document}